\documentclass[12pt]{article}
\usepackage{amsmath}
\usepackage{graphicx}
\usepackage{placeins}
\usepackage{float}
\usepackage{multirow}
\usepackage{amsmath,amssymb}
\usepackage{booktabs}
\usepackage{array}
\usepackage[table]{xcolor}
\usepackage{colortbl}
\usepackage{float}
\usepackage{enumitem}
\usepackage{microtype}
\usepackage{setspace}
\usepackage{fancyhdr}
\usepackage[raggedright]{titlesec}
\usepackage{caption}
\usepackage{multirow}

\usepackage{mdframed}
\usepackage[numbers,sort&compress]{natbib}

\newcolumntype{L}[1]{>{\raggedright\arraybackslash}p{#1}}
\newcolumntype{C}[1]{>{\centering\arraybackslash}p{#1}}
\newcolumntype{R}[1]{>{\raggedleft\arraybackslash}p{#1}}
\begin{document}

\title{An Energy-Based Model of Solo and Cooperative Cycling with Inverse Feasibility Analysis}
\author{Zachary Hinnen, Alfredo Weitzenfeld}
\date{Email: zhinnen@usf.edu, aweitzenfeld@usf.edu}
\maketitle

\begin{abstract}
Competitive cycling performance depends strongly on how riders manage mechanical power under aerodynamic, gravitational, rolling-resistance, and physiological constraints. This paper presents an energy-based modeling framework for comparing solo and cooperative cycling by integrating wind-relative drag, terrain effects, drivetrain losses, drafting interactions, and cumulative mechanical energy expenditure. The framework is used in both a forward and inverse direction: the forward form estimates power and energy requirements under prescribed conditions, while the inverse form solves for speed, distance, or duration under fixed mechanical-energy budgets and physiological feasibility constraints. We evaluate solo and paceline configurations, examine deadline-constrained and energy-limited task scenarios, and compare model outputs against published laboratory and track-cycling benchmarks as literature-anchored magnitude checks rather than direct experimental validation. The results show that drafting and coordinated rider positioning can substantially reduce aerodynamic burden, shift total power demand, and expand the feasible speed--duration envelope under prescribed assumptions. Overall, the model provides a mechanically grounded framework for analyzing solo-versus-cooperative cycling energetics and establishes a basis for future extensions involving rider-specific pacing, rotations, and energy-aware multi-agent control.
\end{abstract}


\section{Introduction}
Performance in competitive cycling is constrained by how effectively riders
regulate mechanical power under strong aerodynamic and physiological limits. At
racing speeds, aerodynamic losses dominate the resistive budget, so
comparatively small changes in posture, spacing, or local flow conditions can
produce meaningful shifts in the power required to sustain a given pace
\cite{Kyle1979,KyleBurke1984,Lukes2005,Grappe1997,Martin1998}. This sensitivity is particularly pronounced in cooperative disciplines such as team pursuit, where required power can be redistributed across riders through coordinated pull lengths, rider order, and drafting exposure 
\cite{Heimans2017,Pugh2022}.

A defining characteristic of road racing is the tension between isolated and
collective motion. Drafting and rotation strategies create an energy-coupled
setting in which tactical choices (e.g., cooperating in a paceline versus
committing to a solo move) alter both the instantaneous cost of locomotion and
the timing of fatigue accumulation \cite{Olds1998,Hoenigman2011,Trenchard2016}.
More broadly, leadership itself carries an energetic penalty in human groups,
motivating repeated role switching as a mechanism for sustaining group
performance over time \cite{Piyapong2007}. Recent aerodynamic studies provide
quantitative, position- and spacing-dependent drag reductions under controlled
conditions, enabling drafting to be parameterized in a physically interpretable
way rather than treated as an abstract efficiency factor
\cite{Belloli2016,Blocken2018}.

The same energy-conservation logic appears across biological collectives and
engineered formations, where individuals exploit wakes, flows, and coordinated
motion to reduce transport costs. Formation flight can yield measurable
energetic savings for followers \cite{HainsworthBadgerow1981}, and theoretical
and empirical work on flocking highlights how collective order emerges from
local interactions in a fluid-mediated environment \cite{Toner2005,TonerTu1998}.
Related optimization pressures are evident in other competitive settings (e.g.,
pacing dynamics in horse racing) \cite{Spence2012} and in organismal evolution
where energetic constraints shape viable body sizes and life-history tradeoffs
\cite{Brown1993}. Motivated by these parallels, this paper develops an
energy-centric framework for comparing solo and cooperative cycling scenarios
while keeping the discussion aligned with broader multi-agent energy
optimization themes \cite{barh2025platooning,carabin2017robotics,Fouad2021}.

In this work, we make three modeling contributions. First, we formulate a mechanical
power model that integrates wind-relative aerodynamics, rolling resistance, and
gravitational load, with cooperative effects entering through a drafting factor
parameterized from reported drag fractions and spacing/yaw sensitivity
\cite{Martin1998,Belloli2016,Blocken2018}. Second, we build an inverse task-feasibility layer that inverts these power/energy relations to answer race-relevant questions under prescribed mechanical-energy budgets: the maximum constant speed for completing a fixed distance, the maximum distance achievable over a fixed time horizon, and budget-limited duration and range at a prescribed pace under limited resources \cite{Poole2016,Ashtiani2023}. Third, we compare the resulting power scaling and inverse predictions against published race and laboratory benchmarks as external consistency checks, with the goal of verifying that the computed magnitudes remain within realistic cycling ranges
\cite{Pugh2022,Smit2025}. Beyond cycling, these components provide a
physics-grounded foundation for future extensions in which energy-aware
formation and role-allocation strategies are transferred to other multi-agent
platforms (e.g., robotic collectives) operating under drag-dominated transport
costs \cite{Fouad2021}.

\section{Literature Review}

Research on competitive cycling has long emphasized aerodynamics as the dominant determinant of performance and energy expenditure at racing speeds. Early wind tunnel experiments established that aerodynamic drag comprises the majority of resistive load once velocity rises above moderate thresholds \cite{KyleBurke1984,Kyle1979}. Subsequent field and laboratory studies confirmed the strong velocity dependence of aerodynamic losses and showed that reductions in effective drag area through posture, equipment, and positioning yield disproportionate performance gains \cite{Martin1998,Lukes2005,Grappe1997}. More recent work combining wind tunnel measurements with Computational Fluid Dynamics (CFD) has further resolved rider--flow interactions in detail, reinforcing aerodynamics as the primary driver of power demand under typical race conditions \cite{Blocken2018,Belloli2016}.

Drafting and cooperative formations amplify these aerodynamic advantages by redistributing drag exposure across riders. Experimental studies demonstrated that trailing riders experience substantial reductions in drag and metabolic cost when positioned in the wake of others \cite{Kyle1979,McCole1990}. Analytical and simulation-based models refined these observations by incorporating rider position, spacing, and formation geometry, showing that drafting benefit decays with inter-rider distance and varies systematically across pacelines and pelotons \cite{Olds1998,Ratamero2013,Blocken2018}. CFD and wind tunnel studies of closely spaced groups further suggest that per-rider drag can approach roughly half of solo values under favorable configurations, motivating cooperative race tactics grounded in aerodynamic workload sharing \cite{Blocken2018,Belloli2016}.

Building on these aerodynamic foundations, energy expenditure modeling in cycling commonly uses force-based formulations that integrate aerodynamic drag, rolling resistance, and gravitational effects to estimate power demand across terrain and speed regimes \cite{Martin1998,Jeukendrup2001}. These models have been shown to predict performance under controlled conditions and clarify how the relative contribution of resistive forces shifts between flat and climbing scenarios \cite{McCole1990}. As a result, pacing decisions can be translated into mechanical energy cost, while drafting is naturally expressed as a reduction in effective aerodynamic load \cite{Martin1998,Olds1998}.

Mechanical power estimates, however, are constrained by physiology: riders exhibit a
sustainable endurance intensity beyond which energetic cost and fatigue increase
nonlinearly, motivating extensions that incorporate critical power, work capacity ($W'$), and recovery dynamics \cite{Poole2016}. Observations from professional stage racing show that fatigue accumulates over time and alters power profiles both within races and across successive stages \cite{Vogt2006}. In track-cycling team pursuit, these constraints are explicitly operationalized by models that manage the expenditure of work above critical power across pulls, exchanges, and recovery intervals \cite{Pugh2022}. Beyond descriptive constraints, optimal pacing has been formulated as a minimum-time optimal control problem on hilly courses using individualized fatigue and recovery dynamics, with switching structure and numerical solutions (e.g., dynamic programming) used to compute near-optimal power/velocity trajectories \cite{Ashtiani2023}. Recent practitioner-oriented work also proposes evidence-based $W'$-balance models that enable real-time monitoring of $W'$ during intermittent efforts and demonstrates how these estimates can directly support pacing decisions in elite track cycling contexts \cite{VanDyck2024}.

To link aerodynamic interaction and physiological limits to competition outcomes, researchers have developed computational and agent-based models of cycling that embed drafting, fatigue, and decision-making into race dynamics. Early simulations demonstrated that cooperative and competitive behaviors can emerge from simple rule sets when energy expenditure and drafting are included \cite{Hoenigman2011}. Later models, including Ratamero’s MOPED framework and related mathematical formulations, showed how peloton formation, group sorting, and breakaway dynamics arise from heterogeneity in rider capacity interacting with distance-dependent drafting benefit \cite{Ratamero2013,Trenchard2015}. Optimization-focused studies further examined when riders should cooperate or attack, revealing trade-offs between drafting savings, fatigue accumulation, and remaining race distance \cite{Olds1998,Griffiths2018}.

In more structured settings, cooperative pacing has been treated as an explicit optimization problem under athlete-specific constraints. Team pursuit studies optimize team composition, rider ordering, and pacing to minimize required power while respecting individual limits \cite{Heimans2017}. Recent analyses show that optimal exchange timing depends strongly on each rider’s critical power and W$'$ capacity, reinforcing fatigue-aware cooperation as a determining factor in performance \cite{Pugh2023}. Empirical comparisons of solo versus tandem cycling further indicate that aerodynamic coupling can be nonlinear, constraining collective efficiency gains even when drafting is present \cite{Smit2025}. Complementary field instrumentation and sensing approaches improve estimation of real-time power demand and aerodynamic variability under realistic conditions, strengthening the link between model-based predictions and race environments \cite{DeLaIglesia2017}.

Although cycling remains the motivating domain, energy-conservation principles extend naturally to biological collectives and other drafting-based sports, where individuals exploit wakes, flows, spacing, and role distribution to reduce transport cost. Formation flight, flocking, peloton dynamics, and vehicle platooning all demonstrate that collective motion can alter the energetic burden experienced by individual agents \cite{beaumont2025drafting}. Related perspectives emphasize that collective efficiency depends on system-level constraints and role distribution, aligning with peloton-inspired interpretations that connect capability thresholds to emergent group structure \cite{trenchard2016rebound}. In adjacent applied cycling contexts, electric and hybrid bicycle work further demonstrates that sensing, routing, and learning-based energy management can trade off speed, terrain variation, and resource constraints to reduce overall energy consumption \cite{DeLaIglesia2017,Cao2024}. Complementary decision-support approaches have also been explored using deep reinforcement learning, where learned policies provide targeted posture recommendations that improve speed with minimal added physiological cost, illustrating how learning-based control can sit on top of predictive cycling models \cite{Demosthenous2022}.

Energy-aware optimization in robotic collectives formalizes these same principles by
treating energy as a first-class constraint that shapes task allocation, sensing, and
formation control. In multi-robot coordination, energy enters directly as a constrained
objective: Notomista \textit{et al.} cast online task allocation as resilient constrained optimization that explicitly minimizes energy while accommodating heterogeneity and feature failures \cite{notomista2022resilient}. At the sensing layer, Yasin \textit{et al.} reduce perception-related power draw through an ``adaptive consciousness'' scheme in which only a leader (or small subset) actively senses and followers selectively enable sensors based on shared state \cite{yasin2021adaptive}. Similar budget-driven design appears in aerial swarms, where Aznar \textit{et al.} integrate pheromone-inspired motion with an analytical energy model to predict deployment energy \emph{a priori} and guide behavior selection under autonomy limits \cite{aznar2018uav}, and in underwater swarm systems such as CoCoRo that emphasize distributed cognition and state propagation to enable scalable collective behavior under constrained resources \cite{schmickl2009cocoro}. At the formation level, energy savings also reflect ``share-the-lead'' logic: truck platooning studies show that periodic position changes can balance drag-induced fuel consumption while limiting maneuver overhead \cite{srisomboon2021platoon}, underwater inspection swarms adapt formations based on battery state to prolong mission time \cite{amory2013faulttolerant}, and robust optimization over time can reduce costly formation switching \cite{dong2024dynamicformation}. Complementing these algorithmic approaches, aerodynamic formation design work quantifies how spacing and layout choices deliver repeatable efficiency gains \cite{qiao2024formationunit}. Finally, numerical optimal-control methods provide a general computational bridge between energy constraints and performance objectives: direct transcription techniques such as Gauss pseudospectral collocation can minimize completion time under fixed energy/power budgets by optimizing the distribution of effort, and although demonstrated in cross-country skiing, the same machinery transfers naturally to cycling time-trial pacing and inverse energy-feasibility problems \cite{Ni2022}.

\section{Mathematical Modeling: Energy Drain Model}
To quantitatively compare solo and cooperative cycling dynamics, we formulate an Energy Drain Model as a structured mechanical-energy accounting framework built from standard cycling power components. The model combines aerodynamic drag, rolling resistance, gravitational load, drivetrain correction, and cooperative drafting effects into a single forward power balance. This forward model is then paired with inverse feasibility calculations that solve for speed, distance, or duration under prescribed mechanical-energy budgets. Thus, the contribution is not the reinvention of the individual cycling power terms, but their integration into a consistent solo-versus-cooperative comparison framework with explicit inverse task-feasibility analysis. The model is constructed as a sequence of component expressions; to support clarity and reproducibility, all physical, physiological, and control parameters used throughout the model are summarized in Tables~1 and 2.

\begin{table}[H]
\caption{Symbol Definitions for the Energy Drain Model (Part I)}
\label{tab:symbols_section3a}
\centering
\begin{tabular}{l p{0.72\linewidth}}
\hline
\textbf{Symbol} & \textbf{Description} \\
\hline
$\rho$ & Air density (kg/m$^3$) \\
$C_dA$ & Aerodynamic drag area of rider+bicycle (m$^2$) \\
$v$ & Rider ground speed (m/s) \\
$v_{\mathrm{rel}}$ &
  Apparent wind speed: $\sqrt{v^2+v_{\mathrm{wind}}^2+2vv_{\mathrm{wind}}\cos\psi}$\\
$v_{\mathrm{wind}}$ & Ambient wind speed (m/s) \\
$m$ & Total mass of rider and bicycle (kg) \\
$g$ & Gravitational acceleration (m/s$^2$) \\
$\theta$ & Road incline angle (rad) \\
$C_{rr}$ & Coefficient of rolling resistance (dimensionless) \\
$\psi$ & Yaw angle between wind direction and travel direction \\
$d$ & Inter-rider gap (m) \\
$\beta_i$ & Position-dependent drag fraction for rider $i$ \\
$L_d$ & Characteristic drafting decay length (m) \\
$\Phi_i(d,\psi)$ & Effective aerodynamic drag multiplier for rider position \\
$n$ & Yaw-attenuation exponent \\
$F_{\mathrm{drag}}$ & Aerodynamic drag force (N) \\
$F_{\mathrm{drag,solo}}$ & Solo drag force (N) \\
$F_{\mathrm{drag},i}$ & Rider $i$ drag force (N) \\
$P_{\mathrm{drag}}$ & Drag power demand (W) \\
$P_{\mathrm{aero}}$ & Aerodynamic power demand (W) \\
$P_{\mathrm{roll}}$ & Rolling-resistance power demand (W) \\
$P_{\mathrm{grav}}$ & Gravitational climbing power demand (W) \\
$P_{\mathrm{mech}}$ & Total mechanical power demand before drivetrain losses (W) \\
$P_{\mathrm{total}}$ & Total rider power requirement after drivetrain correction (W) \\
$\eta_{\mathrm{drive}}$ & Drivetrain efficiency (dimensionless) \\
$P_{\mathrm{CP}}$ & Critical Power (W) \\
$W'$ & Anaerobic work capacity (J or kJ) \\
\hline
\end{tabular}
\vspace{0.5em}
\footnotesize
\raggedright

Table~1 summarizes the symbols used in the Energy Drain Model, including aerodynamic, mechanical, and drafting parameters.
\end{table}
\FloatBarrier

\begin{table}[H]
\caption{Symbol Definitions for the Energy Drain Model (Part II)}
\label{tab:symbols_part2}
\centering
\small
\begin{tabular}{l p{0.66\linewidth}}
\hline
\textbf{Symbol} & \textbf{Description} \\
\hline
$P(t)$ & Instantaneous power demand used in the CP/$W'$ framework (W) \\
$E(T)$ & Cumulative mechanical energy expenditure up to time $T$ (J) \\
$D_{\max}$ & Maximum distance under prescribed mechanical-energy budget \\
$t_{\max}$ & Maximum feasible duration before exhaustion (s or h) \\
$E_{\max}$ & Prescribed mechanical-energy budget for inverse calculations (J or MJ) \\
$\Theta$ & Fixed parameter set used in an inverse solve \\
$v^\star$ & Maximum constant speed under prescribed mechanical-energy budget (m/s or km/h) \\
$T^\star$ & Completion time at $v^\star$ (s or h) \\
$T_{\max}$ & Maximum duration under prescribed speed and mechanical-energy budget (s or h) \\
\hline
\end{tabular}
\vspace{0.5em}
\footnotesize
\raggedright

Table~2 continues the symbol definitions used in the Energy Drain Model.
\end{table}
\FloatBarrier

Using these parameters, we define an energy drain formulation that captures 
the key differences between solo and cooperative cycling. In solo configurations, 
riders experience the full aerodynamic drag and associated power demand, whereas 
in drafting configurations the effective aerodynamic term is adjusted by $\Phi_i$ 
based on rider position and spacing. The physiological framework then provides a 
feasibility layer for interpreting whether a mechanically possible demand is likely 
to be sustainable for a rider.

\subsection{Aerodynamic Drag}
Throughout the simulations, mechanical-energy feasibility is reported separately 
from physiological feasibility: a scenario satisfying a prescribed energy budget 
is not automatically interpreted as rider-sustainable. All governing equations are based on well-established cycling physics and 
biomechanics, including aerodynamic drag, rolling resistance, gravitational 
effects on inclined terrain, and fatigue models drawn from prior experimental 
studies.

\subsubsection{Relative Wind Speed}
Aerodynamic drag depends on the wind speed \emph{relative to the rider},
not on ground speed alone. Where an ambient wind of magnitude
$v_{\mathrm{wind}}$ acts at yaw angle $\psi$ relative to the direction
of travel, the apparent wind speed is given by the vector norm

\begin{equation}
  v_{\mathrm{rel}} =
  \sqrt{v^{2} + v_{\mathrm{wind}}^{2} + 2\,v\,v_{\mathrm{wind}}\cos\psi}.
  \label{eq:vrel}
\end{equation}

\noindent In the special case of still air ($v_{\mathrm{wind}} = 0$),
Eq.~\eqref{eq:vrel} reduces to $v_{\mathrm{rel}} = v$. 

\subsubsection{Aerodynamic Drag Force}
The aerodynamic drag force acting on a cyclist is modeled as
\begin{equation}
F_{\mathrm{drag}} = \frac{1}{2}\,\rho\,C_d A\,v_{\mathrm{rel}}^2 .
\end{equation}
This quadratic drag formulation is standard for bluff bodies moving through air and has been extensively validated in cycling biomechanics and performance modeling \cite{Martin1998,Lukes2005}. The parameters $\rho$ and $C_dA$ capture environmental and rider--bicycle aerodynamic properties, while the dependence on velocity squared reflects inertial air resistance. Importantly, drag depends on the relative wind speed $v_{\mathrm{rel}}$ rather than ground speed, requiring explicit treatment of wind effects \cite{Belloli2016,Fouad2021}.

\subsubsection{Aerodynamic Power}
The instantaneous power required to overcome aerodynamic drag is
\begin{equation}
P_{\mathrm{drag}} = F_{\mathrm{drag}}\,v
= \frac{1}{2}\,\rho\,C_d A\,v_{\mathrm{rel}}^2\,v ,
\label{eq:aero_power}
\end{equation}
This expression follows directly from the definition of mechanical power as force multiplied by velocity and represents the rate at which work must be performed against air resistance. In still air ($v_{\mathrm{rel}} = v$), the equation reduces to the familiar cubic relationship $P_{\mathrm{drag}} \propto v^3$, which has been experimentally validated in cycling power models \cite{Martin1998}. The strong velocity dependence of aerodynamic losses causes drag to dominate total power demand at moderate to high speeds, making even small reductions in effective drag area disproportionately beneficial \cite{Lukes2005}. Because drag depends on apparent wind speed rather than ground speed, environmental wind conditions directly influence power requirements, reinforcing the advantage of drafting and cooperative riding strategies \cite{Belloli2016,Kyle1979}.

\subsection{Drafting Effects}

\subsubsection{Position-Based Drafting Reduction}
The aerodynamic drag experienced by a rider within a formation depends strongly on their position relative to the lead rider. We model this effect as
\begin{equation}
F_{\mathrm{drag},i} = \beta_i\,F_{\mathrm{drag,solo}},
\label{eq:drag}
\end{equation}
where $F_{\mathrm{drag,solo}}$ is the drag force the rider would experience when riding alone at the same speed, and $\beta_i \in (0,1]$ is a position-dependent drag reduction factor. By definition, $\beta_1 \approx 1$ for the lead rider, while trailing riders experience progressively smaller values of $\beta_i$. Wind-tunnel and field studies consistently report substantial drag reductions for sheltered riders, with typical reductions of 20--40\% depending on position within a paceline or group \cite{Kyle1979,Blocken2018}. This formulation provides a compact, discrete approximation of drafting benefit that is well suited to modeling structured formations such as pacelines and team time trials.

\subsubsection{Composite Drafting Factor}

To capture the combined influence of rider position, inter-rider
spacing, and wind direction, we define the composite drafting factor:
\begin{equation}
  \Phi_i(d,\psi) = 1 - (1-\beta_i)\,e^{-d/L_d}\,\cos^{n}\psi
  \label{eq:phi}
\end{equation}
where $d$ is the wheel-to-wheel inter-rider gap (m), $L_d = 1.0$\,m
is the characteristic wake-decay length, $\psi$ is the yaw angle, and
$n = 2$ is the yaw-attenuation exponent \cite{Blocken2018}.

Equation~\eqref{eq:phi} satisfies three physical requirements: as
$d \to 0$, $\Phi_i \to \beta_i$, recovering the empirically tested
drag fraction; as $d \to \infty$, $\Phi_i \to 1.00$, representing
full solo drag; and the $\cos^n\psi$ factor attenuates drafting
benefit under crosswind conditions, reducing maximum benefit by less
than 1\% at $\psi = 5^{\circ}$ and by 25\% at $\psi = 30^{\circ}$
\cite{Belloli2016,Blocken2018}. When $d$ is small and $\psi \approx
0$, $\Phi_i \approx \beta_i$ and Eq.~\eqref{eq:phi} reduces to
Eq.~\eqref{eq:drag}; the full form is used whenever gap or crosswind
variability must be represented.

\begin{table}[H]
\centering
\caption{Composite drafting factor $\Phi_i(d,\psi)$ for
  $\psi = 5^{\circ}$, $L_d = 1.0$\,m, $n = 2$.
  Values approach the empirical $\beta_i$ at close contact and
  converge to 1.00 as gap increases. $\Phi_1 = 1.00$ at all
  gaps by definition.}
\label{tab:phi}
\small
\begin{tabular}{@{}C{2.4cm}C{2.8cm}C{2.8cm}C{2.8cm}@{}}
\toprule
\textbf{Gap} $d$ (m) & \textbf{Position 2}
  & \textbf{Position 3} & \textbf{Position 4} \\
\midrule
0.2 & 0.838 & 0.756 & 0.675 \\
0.5 & 0.880 & 0.819 & 0.759 \\
1.0 & 0.927 & 0.891 & 0.854 \\
2.0 & 0.973 & 0.960 & 0.946 \\
5.0 & 0.999 & 0.998 & 0.997 \\
\bottomrule
\end{tabular}
\end{table}

\subsection{Mechanical Power Requirements}
Aerodynamic power typically dominates at moderate to high speeds on flat 
terrain, while gravitational and rolling resistance contributions become 
increasingly important on inclines or at lower speeds \cite{Martin1998,Lukes2005}. 
Separating these contributions allows cooperative effects such as drafting to be 
applied selectively to the components they physically influence.

\subsubsection{Full Instantaneous Mechanical Power}
All resistive contributions are combined in the full mechanical power balance:
\begin{equation}
  P_{\mathrm{mech}}(t)
  = \underbrace{\Phi_i(d,\psi)\cdot\tfrac{1}{2}\rho C_dA v_{\mathrm{rel}}^2 v}_{%
      \text{aerodynamic term}}
  + \underbrace{mgv\sin\theta}_{\text{gravitational}}
  + \underbrace{C_{rr}mgv\cos\theta}_{\text{rolling resistance}}
  \label{eq:pmech}
\end{equation}
The aerodynamic term is the only component scaled by $\Phi_i$; gravitational 
and rolling-resistance terms remain unchanged regardless of group configuration, 
consistent with validated cycling power models \cite{Martin1998}. Solo and 
cooperative scenarios are therefore compared by modifying only the drafting 
factor while holding terrain-dependent terms fixed.

\subsection{Physiological Constraints: Critical Power Framework}

While the preceding sections define the mechanical power required to sustain a given speed under aerodynamic, drafting, and terrain effects, mechanical feasibility alone does not ensure physiological sustainability. Human power output is constrained by metabolic limits that restrict both the magnitude and duration of exertion. To capture these constraints in a physiologically grounded manner, we adopt the Critical Power (CP) framework, which separates sustainable and unsustainable exercise intensities based on experimentally validated fatigue thresholds \cite{Poole2016,Vogt2006}.

\subsubsection{Instantaneous Power Demand}
The interface between the mechanical and physiological models is defined by
\begin{equation}
P(t) = P_{\mathrm{total}}(t),
\end{equation}
where $P_{\mathrm{total}}(t)$ is the total mechanical power requirement computed from aerodynamic drag, rolling resistance, gravitational load, drafting effects, and drivetrain efficiency. This definition ensures that physiological limits act directly on the same power signal governing motion, rather than on an abstract fatigue variable. As a result, environmental conditions and cooperative effects influence physiological strain exclusively through their impact on required mechanical power \cite{Martin1998,Jeukendrup2001}.

\subsubsection{Anaerobic Work Capacity Depletion}
Physiological fatigue is modeled through depletion of the finite anaerobic work capacity $W'$, governed by
\begin{equation}
\dot{W}'(t) =
\begin{cases}
-(P(t) - P_{\mathrm{CP}}), & P(t) > P_{\mathrm{CP}}, \\
0, & P(t) \le P_{\mathrm{CP}},
\end{cases}
\end{equation}
where $P_{\mathrm{CP}}$ denotes the rider’s Critical Power. When power demand exceeds $P_{\mathrm{CP}}$, the surplus is drawn from $W'$, leading to progressive exhaustion. This formulation reflects the well-established hyperbolic power--duration relationship observed in endurance physiology and replaces phenomenological fatigue multipliers with a finite-capacity mechanism \cite{Poole2016,McCole1990}. Drafting and terrain effects influence $W'$ depletion indirectly by modulating $P(t)$.

\subsubsection{Time to Exhaustion Above Critical Power}
For constant power output above Critical Power, the maximum sustainable duration is given by
\begin{equation}
t_{\max} = \frac{W'}{P - P_{\mathrm{CP}}}.
\end{equation}
This expression quantifies the trade-off between exertion intensity and duration, with higher power surpluses leading to faster exhaustion. In the context of cooperative cycling, this equation characterizes the limited duration of front pulls, attacks, or breakaway efforts, and explains why riders must periodically return to drafting positions to recover \cite{Olds1998,Hoenigman2011}.

\subsubsection{Sustainable Speed Condition}
Long-term sustainable motion is constrained by the inequality
\begin{equation}
P_{\mathrm{total}}(v,\theta,\psi,N) \le P_{\mathrm{CP}},
\end{equation}
which implicitly defines the maximum sustainable speed under given terrain, wind, and group configurations. Because $P_{\mathrm{total}}$ depends on drafting through $\Phi_i(d,\psi)$, cooperative riding allows riders to sustain higher speeds while remaining below their physiological threshold. This condition formalizes the energetic benefit of drafting and provides a natural boundary between steady endurance riding and fatigue-driven transient efforts \cite{Kyle1979,Blocken2018}.

\subsection{Cumulative Energy and Distance}

The preceding sections define the instantaneous mechanical power required to sustain a given motion under aerodynamic, drafting, and terrain effects, subject to physiological feasibility constraints. To evaluate strategies over extended time horizons, such as solo pacing versus cooperative riding, we introduce a cumulative energetic accounting that integrates instantaneous power demand over time.

\subsubsection{Cumulative Energy Expenditure}
Cumulative energy expenditure up to time $T$ is defined as
\begin{equation}
E(T) = \int_0^T P_{\mathrm{total}}(\tau)\,d\tau,
\label{eq:cum_energy}
\end{equation}
where $P_{\mathrm{total}}(t)$ is the total power output requirement of the rider obtained from the mechanical power model. The integration bounds $[0,T]$ represent the full duration of the considered effort, with $T$ corresponding either to a prescribed race segment duration or to the physiologically determined exhaustion time. Equation~\eqref{eq:cum_energy} therefore accumulates all instantaneous power demands over the interval of motion, converting a time-varying power profile into a total energetic cost that can be directly compared across different pacing, drafting, or cooperative strategies. While energy accumulates whenever power is produced, the maximum attainable value of $T$ is governed by physiological feasibility, as determined by the rider’s ability to sustain the required power output over time.

\subsubsection{Maximum Distance Before Exhaustion}
The maximum distance traversable before exhaustion is defined as
\begin{equation}
D_{\max} = \int_0^{t_{\max}} v(t)\,dt,
\label{eq:max_distance}
\end{equation}
where $v(t)$ denotes the rider’s ground speed and $t_{\max}$ is the maximum feasible duration over which the prescribed speed profile can be maintained. The upper integration limit $t_{\max}$ is not fixed, but is determined
by the rider’s ability to sustain the required mechanical power demand over
time. Equation~\eqref{eq:max_distance} therefore converts a feasible motion in time to a spatial performance measure, allowing direct comparison of how different pacing or cooperative strategies translate into achievable distance before exhaustion. Under constant-speed conditions, this expression reduces to $D_{\max}=v\,t_{\max}$, while in general it accommodates variable-speed profiles arising from terrain, drafting transitions, or control policies.

Together, Eqs.~\eqref{eq:cum_energy} and \eqref{eq:max_distance} complete the energy model by linking instantaneous mechanical demands and physiological feasibility to race-scale performance outcomes. Drafting and cooperative riding reduce aerodynamic power demand, thereby lowering the rate of energy accumulation and shifting operating points toward sub-threshold regimes. This dual effect both decreases total energy expenditure and increases feasible duration, providing a quantitative explanation for the performance advantages of cooperative cycling strategies observed in pelotons and team time trials.

\section{Empirical Parameterization}

\subsection{Drafting Efficiency Parameterization}

At elite racing speeds, aerodynamic drag dominates total mechanical power demand,
making drafting the primary mechanism for reducing energy expenditure. While the analytical model represents drafting through the effective multiplier $\Phi_i(d,\psi)$,
empirical studies consistently report position-dependent reductions in
aerodynamic drag that fall within well-defined ranges. Representative drag fractions for elite cyclists are summarized in  Table \ref{tab:drafting_empirical}.
\FloatBarrier
\begin{table}[H]
\caption{Representative Aerodynamic Drag Fractions for Elite Cyclists}
\label{tab:drafting_empirical}
\centering
\begin{tabular}{c c c}
\hline
\textbf{Rider Position} & $\boldsymbol{\beta_i}$ (Range) & \textbf{Approx. Aero Power Reduction} \\
\hline
1 (Leader) & $1.00$ & $0\%$ \\
2 & $0.75$ -- $0.85$ & $15$ -- $25\%$ \\
3 & $0.65$ -- $0.75$ & $25$ -- $35\%$ \\
4 & $0.55$ -- $0.65$ & $35$ -- $45\%$ \\
5+ (Inner) & $0.50$ -- $0.60$ & $40$ -- $50\%$ \\
\hline
\end{tabular}
\end{table}
\FloatBarrier

\begin{figure}[H]
    \centering
    \includegraphics[width=\textwidth]{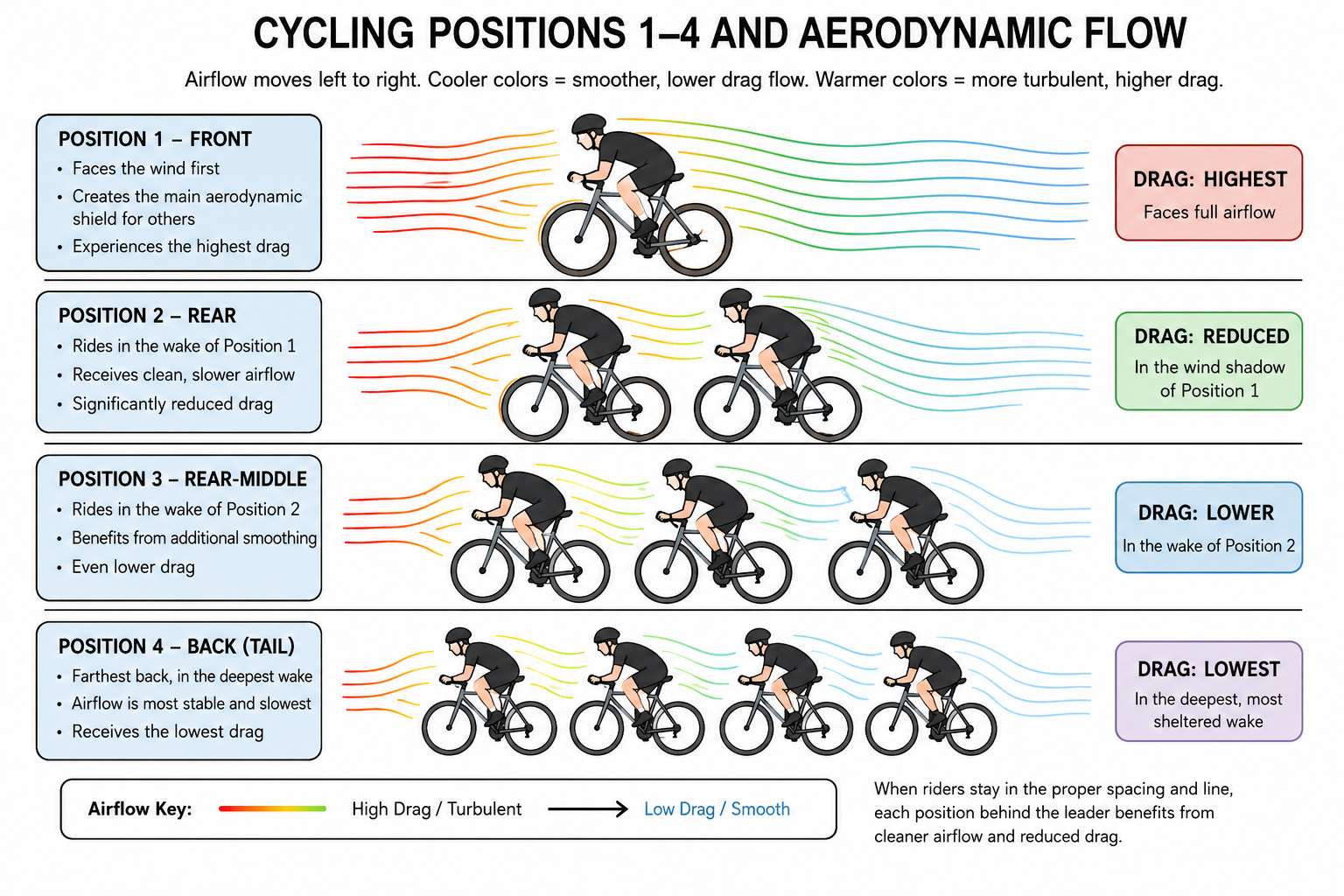}
    \caption{Conceptual aerodynamic interpretation of four riders in a single paceline. The streamline coloring is schematic: warmer colors denote more disturbed, higher-drag flow and cooler colors denote smoother, more sheltered flow. This figure provides the physical intuition behind the position-dependent drafting fractions used later in the model.}
    \label{fig:paceline_aero_positions}
\end{figure}

\noindent The ranges reflect measurements
reported across field experiments, wind-tunnel tests, and computational fluid
dynamics analyses. Early field studies by Kyle demonstrated aerodynamic power
savings of approximately 20--40\% for riders positioned behind a leader,
depending on formation density and speed \cite{Kyle1979}. More recent
wind-tunnel and CFD studies by Blocken \emph{et al.} quantified
position-specific drag ratios in team time-trial formations, reporting drag
fractions approaching $0.50$--$0.60$ for riders embedded deeper within the
group \cite{Blocken2018}. These results consistently show diminishing marginal
benefit beyond the first several riders, as wake sheltering saturates. Figure~\ref{fig:paceline_aero_positions} presents a schematic
four-rider paceline showing how aerodynamic exposure changes with rider
position.

\subsubsection{Spacing and Yaw Sensitivity}

In the proposed formulation, inter-rider spacing $d$ and yaw angle $\psi$
enter the model through $\Phi_i(d,\psi)$ (Eq.~\ref{eq:phi}), which
modulates the effective aerodynamic drag experienced by a sheltered rider.
These quantities do not introduce additional force components; instead,
they parameterize how rapidly drafting benefits diminish as riders separate
longitudinally or as crosswind conditions disrupt wake alignment. Their
influence propagates directly into the aerodynamic portion of the mechanical
power requirement and, by extension, into total power demand.

\begin{table}[H]
\caption{Empirical Spacing and Yaw Values Used to Instantiate Drafting Sensitivity}
\label{tab:spacing_yaw_empirical}
\centering
\begin{tabular}{c c}
\hline
\textbf{Parameter} & \textbf{Value / Range} \\
\hline
Inter-rider spacing $d$ (m) & $0.15$ -- $1.0$ \\
Extended spacing $d$ (m) & $1.0$ -- $5.0$ \\
Yaw angle $\psi$ (deg) & $0^\circ$ -- $5^\circ$ \\
Wake decay length $L_d$ (m) & $\mathcal{O}(1)$ \\
\hline
\end{tabular}
\end{table}
\FloatBarrier

The spacing ranges in Table~\ref{tab:spacing_yaw_empirical} represent different drafting regimes. Elite riders commonly maintain wheel-to-wheel gaps of approximately $0.1$--$0.3$~m, where aerodynamic sheltering is near maximum. To account for realistic fluctuations caused by speed variation, fatigue, and rider positioning, the model uses a broader effective drafting range of $0.15$--$1.0$~m. Experimental and computational studies show that drag reduction decreases substantially with increasing separation, motivating an extended spacing interval of $1.0$--$5.0$~m to capture the transition from effective wake sheltering to isolated riding.

Yaw angles of $0^\circ$--$5^\circ$ represent mild crosswind conditions that reduce drafting effectiveness. The model therefore treats yaw as a modifier that decreases achievable drag savings as flow alignment deteriorates.


\section{Simulations and Results}
\subsection{Power and Energy Evaluation}

To demonstrate how the model quantifies energy
differences between solo and cooperative riding, an illustrative
steady-state example comparing a single cyclist to a four-rider paceline is presented under
nontrivial environmental conditions. All cases share identical wind and terrain
conditions, with cooperative effects entering exclusively through the
aerodynamic term via the drafting factor.

\subsubsection{Simulation Assumptions.}
We consider a steady segment with mild climb and mild crosswind.
Representative parameters are:
$\rho = 1.225~\mathrm{kg/m^3}$, $C_dA = 0.30~\mathrm{m^2}$,
$m = 75~\mathrm{kg}$, $C_{rr} = 0.004$, $g = 9.81~\mathrm{m/s^2}$,
$\eta_{\mathrm{drive}} = 0.97$.
The road incline is set to $\theta = 0.03$ (approximately $3\%$ grade).
A wind of magnitude $v_{\mathrm{wind}}=3~\mathrm{m/s}$ is assumed at yaw angle
$\psi = 5^\circ$ relative to the rider heading. The target ground speed is
fixed at $v = 12.5~\mathrm{m/s}$ (45~km/h). For the four-rider paceline, drag
fractions are instantiated as
$\beta_1 = 1.00$, $\beta_2 = 0.80$, $\beta_3 = 0.70$, and $\beta_4 = 0.60$.

\subsubsection{Relative Wind Speed and Yaw-Attenuated Drafting.}
Aerodynamic drag depends on the apparent wind speed computed via
Eq.~\eqref{eq:vrel}:
\[
  v_{\mathrm{rel}} =
  \sqrt{(12.5)^2+(3.0)^2+2(12.5)(3.0)\cos 5^\circ} = 15.491\;\text{m\,s}
\]
Yaw attenuation enters through $\Phi_i(d,\psi)$ (Eq.~\ref{eq:phi})
via the $\cos^n\psi$ factor. At $\psi = 5^\circ$,
$\cos^2(5^\circ) = 0.992$, so yaw reduces maximum drafting benefit by
less than 1\% in this example --- justifying the previous practice of
absorbing mild yaw into the $\beta_i$ values. The corrected formulation
handles this continuously and consistently for all yaw angles.

\subsubsection{Baseline Aerodynamic, Rolling, and Gravitational Power.}
The aerodynamic power required for a solo rider under wind is
\[
P_{\mathrm{aero,solo}}
=\frac{1}{2}\rho C_dA v_{\mathrm{rel}}^{2}v
=\frac{1}{2}(1.225)(0.30)(15.49^2)(12.5)
= 551.4~\mathrm{W}.
\]
Rolling resistance contributes
\[
P_{\mathrm{roll}}
=C_{rr}mgv\cos\theta
=(0.004)(75)(9.81)(12.5)\cos(0.03)
=36.8~\mathrm{W},
\]
and climbing power contributes
\[
P_{\mathrm{grav}}
=mgv\sin\theta
=(75)(9.81)(12.5)\sin(0.03)
=275.6~\mathrm{W}.
\]
The mechanical and drivetrain-corrected total power follow as
\[
P_{\mathrm{mech}} = P_{\mathrm{aero}} + P_{\mathrm{roll}} + P_{\mathrm{grav}}, \qquad
P_{\mathrm{total}} = \frac{P_{\mathrm{mech}}}{\eta_{\mathrm{drive}}}.
\]

\paragraph{Why baseline power is high under wind and grade.}
The baseline segment is intentionally a high-demand condition: a 3\%
incline ($\theta = 0.03$) and mild crosswind/headwind
($v_{\mathrm{wind}} = 3$\,m\,s, $\psi = 5^\circ$) evaluated at
$v = 45$\,km\,h. Under these assumptions, $v_{\mathrm{rel}} =
15.491$\,m\,s, giving $P_{\mathrm{aero,solo}} = 551.2$\,W while
the incline contributes $P_{\mathrm{grav}} = 275.9$\,W; rolling
resistance is comparatively small ($P_{\mathrm{roll}} = 36.8$\,W)
\cite{Martin1998}. Importantly, drafting scales only the aerodynamic
component, so even deep drafting positions cannot reduce $P_{\mathrm{grav}}$
or $P_{\mathrm{roll}}$.

Using $C_P = 380$\,W and $W' = 20{,}000$\,J from \cite{Pugh2022}, all
configurations in this scenario exceed $C_P$ substantially. The
$W'$-limited durations are: Solo~0.65\,min, Pos.~2~0.84\,min,
Pos.~3~0.98\,min, Pos.~4~1.18\,min, rotation-avg~0.87\,min. This
scenario therefore represents a short high-intensity segment only --- it
is not a valid basis for multi-hour predictions
\cite{Belloli2016,Blocken2018}.

\subsubsection{Configuration Cases}

\paragraph{Case A: Solo Rider.}
With no drafting, the aerodynamic term remains unmodified:
\[
P_{\mathrm{mech,solo}} = 551.4 + 36.8 + 275.6 = 863.8~\mathrm{W},
\]
yielding
\[
P_{\mathrm{total,solo}} = \frac{863.8}{0.97} = 890.5~\mathrm{W}.
\]

\paragraph{Case B: Four-Rider Paceline with Fixed Positions.}
Drafting scales only the aerodynamic component. For rider $i$,
\[
P_{\mathrm{aero},i}=\beta_i P_{\mathrm{aero,solo}},
\qquad
P_{\mathrm{total},i}=\frac{P_{\mathrm{aero},i}+P_{\mathrm{roll}}+P_{\mathrm{grav}}}{\eta_{\mathrm{drive}}}.
\]
Substituting the representative drag fractions yields
\begin{align*}
P_{\mathrm{total},1} &= \frac{(1.00)(551.4)+36.8+275.6}{0.97}=890.5~\mathrm{W},\\
P_{\mathrm{total},2} &= \frac{(0.80)(551.4)+36.8+275.6}{0.97}=776.8~\mathrm{W},\\
P_{\mathrm{total},3} &= \frac{(0.70)(551.4)+36.8+275.6}{0.97}=720.0~\mathrm{W},\\
P_{\mathrm{total},4} &= \frac{(0.60)(551.4)+36.8+275.6}{0.97}=663.1~\mathrm{W}.
\end{align*}
Because rolling and gravitational terms are unaffected by drafting, the
magnitude of savings is governed primarily by the aerodynamic fraction of the
total power demand, which increases under stronger wind.

\paragraph{Case C: Four-Rider Paceline with Constant Rotation.}
If riders rotate such that each spends an equal fraction of time in each
position, the time-averaged power per rider becomes
\[
\overline{P}_{\mathrm{total}}
=\frac{1}{4}\sum_{i=1}^{4}P_{\mathrm{total},i}
=\frac{1}{4}(890.5+776.8+720.0+663.1)
=762.6~\mathrm{W}.
\]
This illustrates that cooperative benefit grows as aerodynamic power occupies a
larger share of the total demand (e.g., under wind), while climbing segments
reduce the relative impact of drafting because $P_{\mathrm{grav}}$ is
unaffected by wake sheltering. Accordingly, the configuration powers in
Sec.~5.1.4 (solo: $890.5$~W; Pos~4: $663.1$~W at $45$~km/h under wind and
$3\%$ grade) should be interpreted as a high-load segment rather than a typical steady-state racing demand. For comparison, published 4-km track team pursuit
data report that lead riders typically sustain approximately $550$--$650$~W at
$\sim 60$~km/h, while mean team power across all positions is approximately
$425$--$460$~W \cite{Pugh2022}. These magnitudes align most closely with the
deeper drafting and rotation-averaged requirements in our race-realistic track
calibration (Sec.~5.1.5), whereas the wind+grade baseline remains more demanding
due to the added gravitational term and increased $v_{\mathrm{rel}}$.

\subsubsection{Race-Realistic Segment Calibration}
\label{subsec:race_realistic_calibration}

To check whether the mechanical model produces race-scale magnitudes, we compare model-predicted positional power demands in a four-rider formation to published track team pursuit power profiles.

\paragraph{Calibration setting and model evaluation.}
We evaluate a track-like segment (flat, negligible wind) so that $\theta=0$ and
$v_{\mathrm{rel}}=v$. All parameters match the baseline model:
$\rho=1.225~\mathrm{kg/m^3}$, $C_dA=0.30~\mathrm{m^2}$, $m=75~\mathrm{kg}$,
$C_{rr}=0.004$, $g=9.81~\mathrm{m/s^2}$, and $\eta_{\mathrm{drive}}=0.97$.
Drafting is instantiated via $\beta_1=1.00$, $\beta_2=0.80$, $\beta_3=0.70$,
$\beta_4=0.60$, with rotation-average $\bar{\beta}=0.775$. At a representative
track speed $v=14.5~\mathrm{m/s}$ ($52.2$~km/h), model power is computed as
\[
P_{\mathrm{total},i}
=
\frac{\beta_i P_{\mathrm{aero,solo}} + P_{\mathrm{roll}}}{\eta_{\mathrm{drive}}},
\qquad
P_{\mathrm{aero,solo}}=\frac{1}{2}\rho C_dA v^3,
\qquad
P_{\mathrm{roll}}=C_{rr}mgv.
\]

\begin{table}[H]
\caption{Model--Literature Comparison: Track Team Pursuit Powers and Laboratory Power Benchmarks}
\label{tab:tp_power_compare_compact_extended}
\centering

\begin{tabular}{lcc}
\hline
\textbf{Quantity} & \textbf{Literature (INT)} & \textbf{Literature (NAT/REG)} \\
\hline
Mean power (W) & $501$ & $463$--$471$ \\
Lead rider power (W) & $658$ & $609$--$613$ \\
Position 2 power (W) & $446$ & $422$--$423$ \\
Position 3 power (W) & $405$ & $370$--$372$ \\
Position 4 power (W) & $426$ & $381$--$392$ \\
\hline
\end{tabular}
\vspace{0.2em}
\noindent\footnotesize Literature values from \cite{Pugh2022}. \normalsize

\vspace{0.6em}

\begin{tabular}{lcc}
\hline
\textbf{Quantity} & \textbf{Solo (mean $\pm$ SD)} & \textbf{Tandem (mean $\pm$ SD)} \\
\hline
Max power (1 s) & $895 \pm 203$ (W) & $830 \pm 268$ (W) \\
Mean power (30 s) & $634 \pm 151$ (W) & $607 \pm 162$ (W) \\
Mean power (10 min) & $282 \pm 80$ (W) & $257 \pm 66$ (W) \\
\hline
\end{tabular}
\vspace{0.2em}
\noindent\footnotesize Laboratory values from \cite{Smit2025}. \normalsize

\vspace{0.6em}

\begin{tabular}{lc}
\hline
\textbf{Quantity} & \textbf{Model (This Work)} \\
\hline
Mean power (rotation avg, W) & $492$ \\
Lead rider power (Pos 1, W) & $622$ \\
Position 2 power (W) & $505$ \\
Position 3 power (W) & $448$ \\
Position 4 power (W) & $391$ \\
\hline
\end{tabular}

\end{table}
\FloatBarrier

\noindent\textbf{Table~\ref{tab:tp_power_compare_compact_extended} description:}
The top block reports race-scale team pursuit power demands by position for
international (INT) and national/regional (NAT/REG) squads \cite{Pugh2022}. The
middle block reports laboratory solo/tandem power benchmarks (short-duration
maximal output and 10-min mean pacing) in trained cyclists unfamiliar with
tandem riding \cite{Smit2025}. The bottom block reports model-predicted powers
computed under flat/no-wind conditions at $52.2$~km/h using the unified
mechanical power formulation and the same position-based drafting fractions
$\beta_1$--$\beta_4$. The model fractions represent
aerodynamic sheltering assumptions applied only to the aerodynamic portion
of the power balance, whereas the literature values are race-averaged power
outputs observed during dynamic cooperative events. The model
should be interpreted as a controlled aerodynamic comparison, while the
literature values reflect the combined effects of drafting, pacing, rider
exchanges, recovery ability, and event-specific coordination.

\begin{figure}[H]
    \centering
    \includegraphics[width=0.92\linewidth]{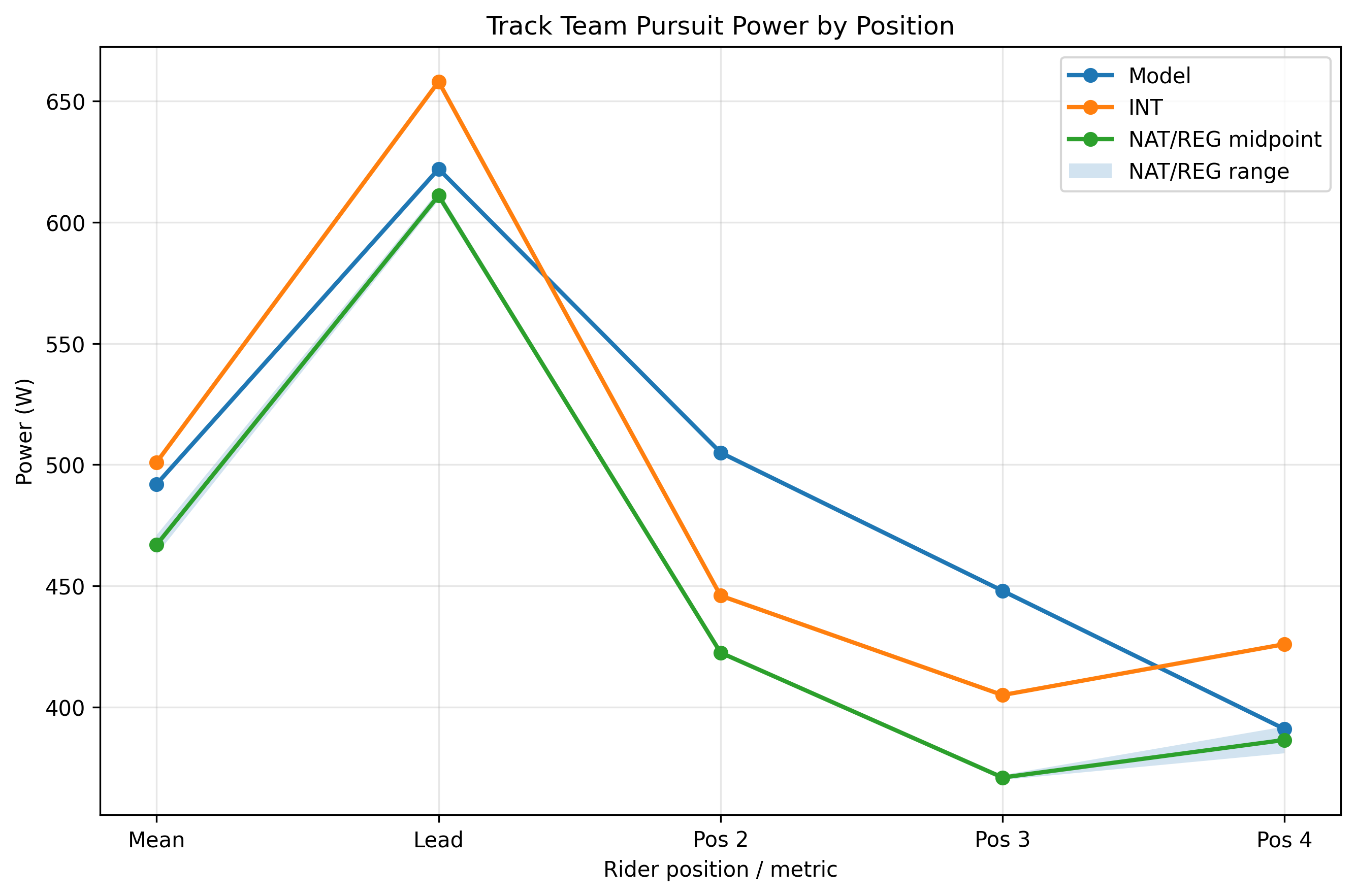}
    \caption{Track team pursuit power by position. The figure visualizes the same race-scale comparisons reported in Table~\ref{tab:tp_power_compare_compact_extended} by plotting model-predicted powers against the published international (INT) and national/regional (NAT/REG) ranges for mean power, lead-rider power, and sheltered positions. The direct position-based format makes it clear that the model is closest to the INT mean and lead-rider values, while the deeper drafting positions approach the broader NAT/REG range.}
    \label{fig:position_power_comparison}
\end{figure}

\paragraph{Power comparison discussion.}
Table~\ref{tab:tp_power_compare_compact_extended} shows that the model reproduces track-scale power magnitudes most closely relative to the INT team pursuit values. The model's leader power ($622$~W) is within $\sim 6\%$ of the INT lead value ($658$~W), and the rotation-average power ($492$~W) is within $\sim 2\%$ of the INT mean ($501$~W), confirming the model captures the correct overall race-scale demand under track-appropriate conditions. At the intermediate sheltered positions the model is somewhat higher than NAT/REG values, which is expected: $\beta_2$, $\beta_3$, and $\beta_4$ are steady-state aerodynamic fractions applied at a single constant speed, producing a monotonic power reduction, whereas published pursuit values are whole-race means shaped by rider exchanges, relief phases, and athlete-specific pacing. Positions~3 and~4 in the literature are therefore not determined by aerodynamic shelter alone, and the deeper-position values should not be expected to align on a one-to-one basis. The primary validation evidence is the agreement at the mean and lead-rider level; the intermediate positions are bounded consistency checks that remain physically plausible.

The laboratory benchmark from \cite{Smit2025} provides an independent check on the model's absolute power scale rather than its drafting efficiency. The reported 30-s mean powers ($\sim 607$--$634$~W) and 1-s peak powers ($\sim 830$--$895$~W) are consistent with the upper-end demands the model produces under high-load conditions. The 10-min tandem results show lower mean power with no change in gross efficiency, indicating that coordination costs reduce cooperative output below the aerodynamic ceiling the model captures. The tandem data therefore represents a lower bound on cooperative performance, not a direct drafting-efficiency comparison.

\subsubsection{Time-Constrained Completion}
All time-constrained results below use the same simulation
assumptions and parameter values as the preceding worked-through example
(mild climb, mild crosswind, and the same instantiated drafting fractions
$\beta_1$--$\beta_4$). In contrast to the constant-speed cases, we now fix the
task distance and vary only the completion time $T$ (i.e., the deadline). For a
fixed distance $D$ and deadline $T$, the required average speed is $v=D/T$, and
the required energy is computed from
$E_{\mathrm{req}} = P_{\mathrm{total}}(v)\,T$.

\paragraph{Race Parameters.}
Task distance $D = 160.9$\,km (100\,miles). Deadlines set to
$T \in \{5.0, 5.5, 6.0\}$\,h under steady-segment assumptions
($\theta=0.03$, $v_{\mathrm{wind}}=3$\,m\,s, $\psi=5^\circ$).
Corresponding average speeds are $v = D/T \in \{32.2, 29.3, 26.8\}$\,km\,h.

\begin{table}[H]
\centering
\caption{Deadline feasibility for a 100-mile task with
  $E_{\mathrm{req}} = P_{\mathrm{total}}\times T$.}
\label{tab:t6}
\small
\begin{tabular}{@{}C{1.8cm}L{2.6cm}C{1.8cm}C{1.8cm}C{1.8cm}@{}}
\toprule
\textbf{Deadline} & \textbf{Config.}
  & $v$ (km\,h) & $P_{\mathrm{total}}$ (W)
  & $E_{\mathrm{req}}$ (MJ) \\
\midrule
\multirow{5}{*}{5.0\,h}
  & Solo / Pos.~1 & 32.2 & 472 & 8.49 \\
  & Position~2    & 32.2 & 423 & 7.62 \\
  & Position~3    & 32.2 & 399 & 7.19 \\
  & Position~4    & 32.2 & 375 & 6.75 \\
  & Rotation avg. & 32.2 & 417 & 7.51 \\
\midrule
\multirow{5}{*}{\textbf{5.5\,h}}
  & \textbf{Solo / Pos.~1} & \textbf{29.3} & \textbf{400}
    & \textbf{7.92} \\
  & Position~2    & 29.3 & 362 & 7.17 \\
  & Position~3    & 29.3 & 343 & 6.79 \\
  & Position~4    & 29.3 & 324 & 6.41 \\
  & Rotation avg. & 29.3 & 357 & 7.07 \\
\midrule
\multirow{5}{*}{6.0\,h}
  & Solo / Pos.~1 & 26.8 & 346 & 7.47 \\
  & Position~2    & 26.8 & 315 & 6.81 \\
  & Position~3    & 26.8 & 300 & 6.48 \\
  & Position~4    & 26.8 & 284 & 6.14 \\
  & Rotation avg. & 26.8 & 311 & 6.73 \\
\bottomrule
\multicolumn{5}{@{}l@{}}{\footnotesize Bold 5.5\,h row highlights the selected comparison scenario used in the discussion.}
\end{tabular}
\end{table}
\FloatBarrier

\noindent Deadline feasibility summary.
Table~\ref{tab:t6} shows that deadline tightness determines whether drafting is a performance advantage or a physiological necessity. At the 6.0\,h deadline ($v = 26.8$\,km\,h), all configurations including the solo rider fall below $C_P$, so the task is physiologically sustainable regardless of formation. At 5.5\,h ($v = 29.3$\,km\,h), the solo rider reaches 105\% of $C_P$ and exhausts $W'$ in approximately 17\,minutes, making the task infeasible alone, while Positions~2--4 and the rotation average all remain sub-$C_P$ and indefinitely sustainable. At 5.0\,h ($v = 32.2$\,km\,h), only Position~4 clears the threshold; all other configurations are $W'$-limited within 4-17\,minutes. The 5.5\,h deadline is therefore the critical operating point in this scenario: it is the speed at which cooperative riding converts a physiologically infeasible solo effort into a sustainable team one, which is the clearest quantitative expression of the drafting benefit the model produces.

\subsection{Energy-Constrained Inverse Scenarios}
\subsubsection{Inverse Formulation and Definitions}
To complement the forward mapping from parameters to power/energy, we also
perform inverse calculations in which an energy budget is prescribed and
parameters such as speed, time, or distance are solved for.
These inversions use the same drivetrain-corrected power demand
$P_{\mathrm{total}}(\cdot)$ defined in the mechanical formulation, and the same
cumulative energy definition $E(t)=\int_0^t P_{\mathrm{total}}(\tau)\,d\tau$.

\paragraph{Constant-parameter shorthand.}
We use $\Theta$ to denote the set of parameters
held fixed during a given inverse solve, including aerodynamic, terrain, wind,
and formation quantities. In particular,
\begin{equation}
\Theta \triangle
\{\rho,\,C_dA,\,m,\,C_{rr},\,g,\,\eta_{\mathrm{drive}},\,\theta,\,
\mathbf{v}_{\mathrm{wind}},\,\psi,\,\Phi_{\mathrm{draft}}(i,d,N,\psi)\}.
\end{equation}
$P_{\mathrm{total}}(v;\Theta)$ is interpreted as the total rider
power required at ground speed $v$ under fixed conditions $\Theta$.

\paragraph{Energy for a constant-speed segment.}
For a steady segment traveled at constant speed $v$ over distance $D$, the
duration is $T=D/v$ and $P_{\mathrm{total}}(v;\Theta)$ is constant over the
segment. Substituting into $E(t)=\int_0^t P_{\mathrm{total}}(\tau)\,d\tau$ gives
\begin{equation}
E(D,v;\Theta)
=
\int_{0}^{T} P_{\mathrm{total}}(v;\Theta)\,dt
=
P_{\mathrm{total}}(v;\Theta)\,T
=
P_{\mathrm{total}}(v;\Theta)\,\frac{D}{v}.
\label{eq:E_identity}
\end{equation}
Equation~\eqref{eq:E_identity} is the core relation used to invert energy
constraints into speed, time, or distance.

\paragraph{Inverse-A: Maximum speed to complete a fixed distance under energy budget}
Given a target distance $D$ and available energy $E_{\max}$, the maximum
constant speed $v^\star$ is given by
\begin{equation}
P_{\mathrm{total}}(v^\star;\Theta)\,\frac{D}{v^\star}=E_{\max}.
\label{eq:vstar_from_ED}
\end{equation}
by defining a scalar as $f(v)=0$ and using one-dimensional root finding  over
an interval $[v_{\min},v_{\max}]$. Once $v^\star$ is obtained, the
fastest completion time follows directly from kinematics:
\begin{equation}
T^\star=\frac{D}{v^\star}.
\label{eq:Tstar_from_vstar}
\end{equation}

\paragraph{Inverse-B: Maximum distance under energy budget at prescribed speed}
Given a constant speed $v$ and energy budget $E_{\max}$,
rearranging~\eqref{eq:E_identity} yields the maximum achievable distance
\begin{equation}
D_{\max}(v;\Theta)=\frac{E_{\max}\,v}{P_{\mathrm{total}}(v;\Theta)}.
\label{eq:Dmax_from_Ev}
\end{equation}
The corresponding maximum duration at that speed is
\begin{equation}
T_{\max}(v;\Theta)=\frac{D_{\max}}{v}=\frac{E_{\max}}{P_{\mathrm{total}}(v;\Theta)}.
\label{eq:Tmax_from_Ev}
\end{equation}

\paragraph{Inverse-C: Speed and distance over a fixed time horizon}
If a time horizon $T$ is specified (e.g., a segment or pull duration), the
energy constraint becomes
\begin{equation}
E_{\max}=P_{\mathrm{total}}(v^\star;\Theta)\,T,
\label{eq:vstar_from_ET}
\end{equation}
which can again be solved for $v^\star$ by one-dimensional root finding. The
achievable distance is then
\begin{equation}
D^\star=v^\star T.
\label{eq:Dstar_from_vT}
\end{equation}

\begin{table}[H]
\caption{Inverse-Solution Symbols}
\label{tab:inverse_symbol_defs}
\centering
\begin{tabular}{c c c}
\hline
\textbf{Symbol} & \textbf{Definition} & \textbf{Scenario} \\
\hline
$v^\star$   & Max budgeted speed    & Fixed $D$ or $T$ \\
$T^\star$   & Time at $v^\star$     & Fixed $D$ \\
$T_{\max}$  & Max budgeted duration & Fixed $v$ \\
$D_{\max}$  & Max budgeted distance & Fixed $v$ or $T$ \\
\hline
\end{tabular}
\end{table}
\FloatBarrier

\noindent Table \ref{tab:inverse_symbol_defs} summarizes the inverse quantities used in the prescribed
mechanical-energy-budget scenarios. Here, ``budgeted'' means determined
by the imposed mechanical-energy constraint $E_{\max}$ under the fixed
assumptions $\Theta$, not necessarily by full physiological sustainability.


\subsubsection{Fixed-Distance: Energy-Budget-Limited Completion Speed}

The mechanical energy budget $E_{\max}$ is derived directly from the
Critical Power framework rather than assigned arbitrarily. For a
sub-threshold sustained effort at fraction $\alpha$ of $C_P$ over
duration $T$:
\[
  E_{\max} = \alpha\,C_P \cdot T, \qquad \alpha \in (0,1)
\]

\begin{table}[H]
\centering
\caption{Physiologically grounded $E_{\max}$ values used across the
  inverse scenarios. Each budget represents externally delivered
  mechanical work derived from a prescribed fraction of $C_P = 380$\,W
  sustained over the corresponding duration. The 3.6\,MJ
  long-endurance value is used for the fixed-distance and fixed-time
  scenarios; 2.0\,MJ is used for the fixed-speed table.}
\label{tab:emax}
\small
\begin{tabular}{@{}L{3.8cm}C{1.5cm}C{1.5cm}C{1.8cm}C{2.0cm}@{}}
\toprule
\textbf{Scenario} & $\alpha$ & $T$ & $\bar{P}$ (W) & $E_{\max}$ (MJ) \\
\midrule
1.5\,h criterium & 0.90 & 1.5\,h & 342 & 1.847 \\
3.0\,h road race & 0.82 & 3.0\,h & 312 & 3.365 \\
Long endurance   & 0.66 & 4.0\,h & 250 & 3.600 \\
\bottomrule
\end{tabular}
\end{table}

The budgets in Table~\ref{tab:emax} span high-intensity criterium
efforts through long-endurance scenarios and represent externally
delivered mechanical work rather than metabolic energy expenditure.
Because gross mechanical efficiency imperfectly converts metabolic
input to external work, the corresponding metabolic expenditure is
substantially larger than the mechanical budget and is not reported
here. The inverse scenarios should therefore be interpreted as
mechanically and physiologically bounded workload cases under
prescribed fractions of $C_P$, not as direct fueling-rate estimates.
The long-endurance value of 3.6\,MJ is used for Scenario~A below,
as it best represents the sustained demand of a 100-mile
fixed-distance task.

\paragraph{Scenario A.}

Given a fixed task distance $D$, the maximum constant speed $v^{\star}$ satisfying the energy constraint $P_{\mathrm{total}}(v^{\star};\,\Theta)\cdot D/v^{\star} = E_{\max}$ is solved numerically, with the corresponding completion time $T^{\star} = D/v^{\star}$. All configurations are evaluated under flat, no-wind conditions so that the aerodynamic term is the sole source of variation between rider positions, isolating the drafting effect cleanly.

\begin{table}[H]
\centering
\caption{Energy-limited completion speed under $E_{\max} = 3.6$\,MJ, flat, no wind. All 100-mile entries are sub-$C_P$. At 75\,miles the required speed rises sufficiently that deeper drafting positions exceed $C_P$ and become $W'$-limited; those entries represent attainable speeds under intermittent pacing only.}
\label{tab:t8}
\small
\begin{tabular}{@{}C{1.7cm}L{2.3cm}C{1.8cm}C{1.4cm}C{1.3cm}C{2.4cm}@{}}
\toprule
\textbf{Distance} & \textbf{Config.} & $v^{\star}$ (km\,h) & $T^{\star}$ (h) & $P$ (W) & $C_P$ status \\
\midrule
\multirow{5}{*}{100\,mi}
  & Solo / Pos.~1 & 36.4 & 4.42 & 226 & Sub-$C_P$ (60\%) \\
  & Position~2    & 40.7 & 3.96 & 253 & Sub-$C_P$ (67\%) \\
  & Position~3    & 43.5 & 3.70 & 270 & Sub-$C_P$ (71\%) \\
  & Position~4    & 47.0 & 3.43 & 292 & Sub-$C_P$ (77\%) \\
  & Rotation avg. & 41.3 & 3.90 & 257 & Sub-$C_P$ (68\%) \\
\midrule
\multirow{5}{*}{75\,mi}
  & Solo / Pos.~1 & 42.8 & 2.82 & 355 & Sub-$C_P$ (93\%) \\
  & Position~2    & 47.9 & 2.52 & 397 & $W'$ 20\,min \\
  & Position~3    & 51.2 & 2.36 & 424 & $W'$ 8\,min \\
  & Position~4    & 55.3 & 2.18 & 458 & $W'$ 4\,min \\
  & Rotation avg. & 48.6 & 2.48 & 403 & $W'$ 15\,min \\
\bottomrule
\end{tabular}
\end{table}

At 100\,miles, all configurations remain comfortably below $C_P$, with mean powers ranging from 226\,W for the solo rider (60\% of $C_P$) to 292\,W for Position~4 (77\% of $C_P$). The drafting benefit manifests entirely as a speed advantage at identical mechanical cost: Position~4 completes the distance 29\% faster than the solo rider (3.43\,h vs.\ 4.42\,h), and the rotation-average case sits 14\% faster (3.90\,h), reflecting the time-averaged benefit of shared lead duty. At 75 miles the required speeds are higher, and the CP boundary becomes binding for most cooperative configurations. The solo configuration remains sub-CP at 93\% of CP, while the rotation-average case sits slightly above threshold and is therefore W'-limited to approximately 15 minutes at the reported power. Positions 2--4 also exceed CP and should be interpreted as upper-bound speed estimates under intermittent-effort pacing rather than steady-state predictions.

\subsubsection{Fixed-Time: Maximum Achievable Distance}
\paragraph{Scenario B.}
For a fixed horizon $T$, we solve for the maximum constant speed
$v^\star$ that satisfies the energy constraint over the full duration and report
$D_{\max}=v^\star T$. Under $E_{\max} = 3.6$\,MJ (flat, no wind):

\begin{table}[H]
\centering
\caption{Maximum achievable distance, $E_{\max} =
  3.6$\,MJ, flat/no-wind. All entries sub-$C_P$. Drafting extends
  range by 17--18\% at each time horizon.}
\label{tab:t9}
\small
\begin{tabular}{@{}C{1.5cm}L{2.8cm}C{2.0cm}C{2.2cm}C{1.8cm}@{}}
\toprule
\textbf{Time} & \textbf{Config.}
  & $v^\star$ (km\,h) & $D_{\max}$ (km) & $P$ (W) \\
\midrule
\multirow{5}{*}{3.0\,h}
  & Solo / Pos.~1 & 41.9 & 125.6 & 333 \\
  & Position~2    & 45.0 & 134.9 & 333 \\
  & Position~3    & 46.9 & 140.8 & 333 \\
  & Position~4    & 49.3 & 147.9 & 333 \\
  & Rotation avg. & 45.4 & 136.3 & 333 \\
\midrule
\multirow{5}{*}{3.5\,h}
  & Solo / Pos.~1 & 39.6 & 138.6 & 286 \\
  & Position~2    & 42.5 & 148.9 & 286 \\
  & Position~3    & 44.4 & 155.3 & 286 \\
  & Position~4    & 46.6 & 163.1 & 286 \\
  & Rotation avg. & 43.0 & 150.4 & 286 \\
\midrule
\multirow{5}{*}{4.0\,h}
  & Solo / Pos.~1 & 37.7 & 150.9 & 250 \\
  & Position~2    & 40.5 & 162.0 & 250 \\
  & Position~3    & 42.3 & 169.0 & 250 \\
  & Position~4    & 44.4 & 177.4 & 250 \\
  & Rotation avg. & 40.9 & 163.7 & 250 \\
\bottomrule
\multicolumn{5}{@{}l@{}}{\footnotesize All entries sub-$C_P$.
  $P = E_{\max}/T$ is identical within each time horizon.}
\end{tabular}
\end{table}

Table~\ref{tab:t9} illustrates a structural property of the Inverse-B
problem: because $P = E_{\max}/T$ is fixed by the budget and time horizon
alone, \emph{all configurations operate at the same mean power within a
given row}. Drafting does not reduce the power a rider must produce over
the allotted time --- it reduces the aerodynamic resistance at any given
speed, so the rider can travel further with the same output. At 3.0\,h,
Position~4 extends range by 17.8\% relative to the solo rider
(147.9\,km vs.\ 125.6\,km), and the rotation-average case sits 8.5\%
above solo, reflecting the energy savings of shared lead duty. The range
gap between configurations widens slightly at shorter time horizons
because the admissible speed is higher, increasing the aerodynamic share
of total demand and amplifying the benefit of reduced drag. All entries
across all time horizons remain sub-$C_P$, confirming that $E_{\max} =
3.6$\,MJ represents a physiologically sustainable long-endurance budget.

\subsubsection{Fixed-Speed: Budget-Limited Duration and Distance}
\paragraph{Scenario C.}
Under $E_{\max} = 2.0$\,MJ (flat, no wind):

\begin{table}[H]
\centering
\caption{Budget-limited duration and distance with $E_{\max}=2.0$\,MJ under flat, no-wind conditions.}
\label{tab:t10}
\small
\begin{tabular}{@{}C{1.8cm}L{2.6cm}C{1.8cm}C{2.0cm}C{2.2cm}@{}}
\toprule
\textbf{Speed} & \textbf{Config.}
  & $P$ (W) & $T_{\max}$ (h) & $D_{\max}$ (km) \\
\midrule
\multirow{4}{*}{40\,km\,h}
  & Solo / Pos.~1 & 293.6 & 1.89 & 75.7 \\
  & Position~2    & 241.6 & 2.30 & 92.0 \\
  & Position~3    & 215.6 & 2.58 & 103.1 \\
  & Position~4    & 189.6 & 2.93 & 117.2 \\
\midrule
\multirow{4}{*}{45\,km\,h}
  & Solo / Pos.~1 & 407.9 & 0.20 & 9.0 \\
  & Position~2    & 333.9 & 1.66 & 74.9 \\
  & Position~3    & 296.9 & 1.87 & 84.2 \\
  & Position~4    & 259.9 & 2.14 & 96.2 \\
\midrule
\multirow{4}{*}{50\,km\,h}
  & Solo / Pos.~1 & 549.7 & 0.03 & 1.6 \\
  & Position~2    & 448.2 & 0.08 & 4.1 \\
  & Position~3    & 397.4 & 0.32 & 16.0 \\
  & Position~4    & 346.7 & 1.60 & 80.1 \\
\bottomrule
\end{tabular}
\end{table}

Table~\ref{tab:t10} shows distinct operating
regimes across the three fixed speeds. At 40\,km\,h, all
configurations are energy-limited and sub-$C_P$; drafting simply extends
how long the budget lasts, with Position~4 sustaining effort for 2.93\,h
and covering 117.2\,km against the solo rider's 1.89\,h and 75.7\,km ---
a 55\% range advantage. At 45\,km\,h, the solo rider crosses the
$C_P$ threshold: $W'$ is exhausted in 12\,minutes and the task collapses
to 9.0\,km, while Positions~2--4 remain energy-limited and cover
75--96\,km. This is the clearest demonstration in the paper of drafting
as a physiological enabler rather than a mere efficiency gain. At
50\,km\,h, only Position~4 remains energy-limited; all other
configurations are $W'$-limited within minutes and the results should be
read as sprint-effort capacity rather than endurance predictions.

\subsection{Inverse Feasibility Benchmark Against 4-km Team Pursuit Data}

This section applies the inverse-A mapping to a 4-km team pursuit
task as a literature-anchored magnitude check. The same flat/no-wind
mechanical model, rotation-average drafting fraction $\bar{\beta} =
0.775$, and inverse formulation from Section~5.2 are used without
modification. No additional multipliers or penalty terms are introduced.

\paragraph{Worked verification.}
For a fixed distance $D = 4000$\,m under flat track conditions
($\theta = 0$, $v_{\mathrm{wind}} = 0$), the energy budget is derived
directly from the published event data as $E = P_{\mathrm{mean}}
\times T = 501\,\text{W} \times 229.9\,\text{s} = 115.2$\,kJ
\cite{Pugh2022}. The metabolic cross-check gives $115.2\,\text{kJ}
\div 0.235 = 490$\,kJ metabolic, equivalent to approximately 29\,g
of carbohydrate for a four-minute maximal effort, consistent with
published physiology for short maximal events \cite{Jeukendrup2001}.
Applying the inverse-A mapping with $E_{\max} = 115$\,kJ yields a
predicted speed of 47.7\,km\,h and a completion time of
approximately 5.04\,min.

\paragraph{Literature comparison.}
Table~\ref{tab:pursuit_anchors} reports the published finishing times,
mean powers, lead-rider powers, per-rider energy budgets, and
literature speeds for three competition levels \cite{Pugh2022}.

\begin{table}[H]
\centering
\caption{4-km team pursuit literature anchors \cite{Pugh2022}.
  Per-rider energy $E = P_{\mathrm{mean}} \times T$.}
\label{tab:pursuit_anchors}
\small
\begin{tabular}{@{}ccccccc@{}}
\toprule
\textbf{Level} & $T$ (min:s) & $P_{\mathrm{mean}}$ (W)
  & $P_{\mathrm{lead}}$ (W) & $E$ (kJ) & $v_{\mathrm{lit}}$ (km\,h) \\
\midrule
INT & 3:49.9 & 501 & 658 & 115.2 & 62.6 \\
NAT & 3:56.7 & 471 & 609 & 111.5 & 60.8 \\
REG & 4:05.4 & 463 & 613 & 113.6 & 58.7 \\
\bottomrule
\end{tabular}
\end{table}

Track pursuit riders use specialist equipment and aerodynamic
positions that produce substantially lower drag than the road-position
$C_dA = 0.30$\,m$^2$ used throughout this paper. To separate
aerodynamic specification error from model error, a pursuit-appropriate
$C_dA$ is inferred for each level from the reported lead-rider power
and finishing speed. The lead rider is used as the reference because
they operate at full solo drag, making their power output the cleanest
available signal for a $C_dA$ estimate. The inferred values and
corresponding inverse-predicted speeds under both aerodynamic
assumptions are reported in Tables~\ref{tab:pursuit_cda}
and~\ref{tab:pursuit_speeds}. $v^{\star}_{0.30}$ denotes the
inverse-predicted speed using the road-aero value; $v^{\star}_{
\mathrm{cal}}$ denotes the speed using the inferred pursuit $C_dA$.

\begin{table}[H]
\centering
\caption{Inferred pursuit $C_dA$ values from lead-rider power
  and finishing speed.}
\label{tab:pursuit_cda}
\small
\begin{tabular}{@{}ccc@{}}
\toprule
\textbf{Level} & $C_dA_{\mathrm{inf}}$ (m$^2$)
  & $v_{\mathrm{lit}}$ (km\,h) \\
\midrule
INT & 0.182 & 62.6 \\
NAT & 0.183 & 60.8 \\
REG & 0.206 & 58.7 \\
\bottomrule
\end{tabular}
\end{table}

The inferred values of 0.182--0.206\,m$^2$ are consistent with the
lower-drag postures and time-trial equipment typical of elite track
pursuit, and are meaningfully smaller than the road-position value.

\begin{table}[H]
\centering
\caption{Inverse-A predicted speeds under road-aero and
  pursuit-calibrated $C_dA$ assumptions.}
\label{tab:pursuit_speeds}
\small
\begin{tabular}{@{}ccc@{}}
\toprule
\textbf{Level} & $v^{\star}_{0.30}$ (km\,h)
  & $v^{\star}_{\mathrm{cal}}$ (km\,h) \\
\midrule
INT & 47.7 & 61.2 \\
NAT & 46.8 & 59.9 \\
REG & 47.3 & 57.1 \\
\bottomrule
\end{tabular}
\end{table}

\begin{figure}[H]
    \centering
    \includegraphics[width=0.90\linewidth]{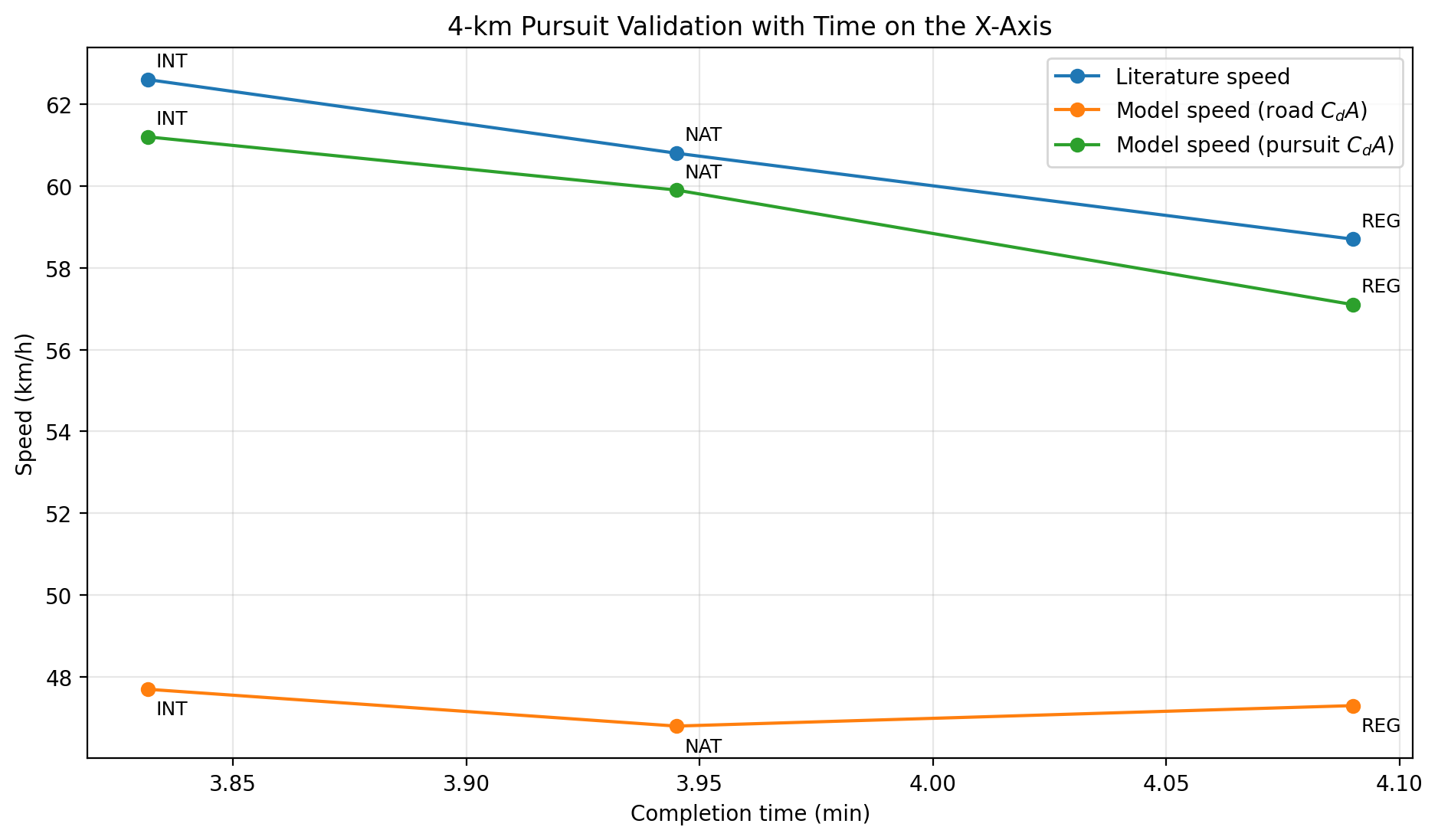}
    \caption{4-km pursuit magnitude check in completion-time/speed space under two aerodynamic assumptions.}
    \label{fig:pursuit_speed_cda_validation}
\end{figure}

Figure~\ref{fig:pursuit_speed_cda_validation} plots these results in
completion-time/speed space. Under the road-aero assumption the
model predicts 46.8--47.7\,km\,h, well below the literature
speeds of 58.7--62.6\,km\,h. When pursuit-calibrated $C_dA$
values are substituted, predicted speeds shift to
57.1--61.2\,km\,h, confirming that aerodynamic specification
is the primary source of the baseline discrepancy rather than the
inverse formulation itself. Residual differences reflect the
steady-state assumption; the published data include non-constant
pacing, rider exchanges, and a standing-start acceleration phase. The
kinetic energy associated with reaching cruise speed accounts for
approximately 9--10\% of the per-rider event budget
($E_{\mathrm{kin}} = \tfrac{1}{2}mv^2$: 11.34\,kJ for INT,
10.70\,kJ for NAT, 9.97\,kJ for REG), so the inverse model is best
understood as a steady-state equivalent comparison against
$E_{\mathrm{steady}} = E_{\mathrm{event}} -
\tfrac{1}{2}mv_{\mathrm{cruise}}^2$ rather than the full event energy.

\paragraph{Leave-one-out magnitude check.}
To avoid calibrating and checking against the same data, a
leave-one-out procedure is applied: for each held-out level, $C_dA$ is
estimated as the mean of the two remaining inferred values and used
to predict the held-out speed.
\begin{table}[H]
\centering
\caption{Leave-one-out magnitude check. Residual errors of
  $\pm$2--4\,km\,h are consistent with the steady-state
  assumption and the exclusion of dynamic pacing effects.}
\label{tab:loo}
\small
\begin{tabular}{@{}ccccc@{}}
\toprule
\textbf{Level} & $C_dA$ from others (m$^2$)
  & $v^{\star}$ (km\,h)
  & $v_{\mathrm{lit}}$ (km\,h) & Error \\
\midrule
INT & 0.1945 & 59.23 & 62.6 & $-$3.37 \\
NAT & 0.1940 & 58.23 & 60.8 & $-$2.57 \\
REG & 0.1825 & 60.67 & 58.7 & $+$1.97 \\
\bottomrule
\end{tabular}
\end{table}
Predictions remain within 3.4\,km\,h of the literature values
across all three held-out levels, suggesting the model produces
physically plausible speed estimates at pursuit scale when
race-appropriate aerodynamics are specified.

\section{Discussion and Future Work}

\subsection{Summary of Findings and Practical Value}

This work presented a mechanical and energy-based framework for cycling
performance that captures how power demand and cumulative energy usage arise
from the combined effects of aerodynamics, rolling resistance, gravitational
loading, wind, and cooperative riding behavior. By treating these factors as
interacting rather than isolated, the model provides a more faithful
representation of real racing conditions and supports direct comparison between
solo and cooperative cycling within one consistent mathematical structure.
Importantly, the same framework can be used both in the forward direction
(to estimate power and energy expenditure) and in the inverse direction
(to solve for budget-limited distance, time, or speed under a prescribed
mechanical-energy constraint).

A key outcome of this approach is that it produces physically plausible power
magnitudes under realistic environmental and group conditions. The literature-anchored magnitude checks showed that the leader and rotation-average powers produced by the model are consistent with
published 4-km team pursuit values, where international
teams report mean powers near $500$~W and lead-rider powers on the order of
$600$--$650$~W, with national/regional teams somewhat lower \cite{Pugh2022}.
Likewise, the short-duration power levels generated by the model under
aggressive or high-load conditions fall within the same general range as
laboratory tests in which trained cyclists produced 30-s mean powers above
$600$~W and 1-s peak powers approaching $900$~W under solo conditions
\cite{Smit2025}. These comparisons do not make every modeled scenario a
direct race prediction, but they do show that the framework remains well
scaled relative to observed cycling performance.

Beyond corroborating output magnitudes, the framework clarifies why
cooperative riding is so effective. Drafting reduces the aerodynamic
share of total power demand, and when this reduction is paired with
coordinated positioning and role rotation, riders can sustain higher
speeds while slowing individual energy depletion. The simulations
further reveal the physiological threshold effect of drafting: at the
5.5\,h/100-mile benchmark on mixed terrain, the solo rider requires
400\,W ($105\%$ of $C_P$) and exhausts $W'$ in approximately
17\,minutes, making the task physiologically infeasible alone, while
the rotation-average rider requires only 357\,W ($94\%$ of $C_P$)
and can sustain the effort indefinitely. Cooperative riding therefore
does not merely reduce energy cost --- at this operating point it is
the mechanism that makes the task physiologically possible at all.

The addition of the inverse layer gives the framework a more practical role.
Rather than only estimating what a rider or group expends, it also determines
what is mechanically admissible under specified assumptions and prescribed
mechanical-energy budgets. This makes it possible to evaluate maximum
constant speed for completing a fixed distance, maximum distance attainable
over a fixed time horizon, and budget-limited duration and range at a
prescribed pace. In that sense, the model moves beyond descriptive analysis
and toward task-feasibility evaluation under explicit mechanical constraints.

\subsection{Extensions Within Cycling}

Because drafting is parameterized in terms of rider position, spacing, group
size, and environmental exposure, the framework also establishes a foundation
for deeper study of drafting dynamics themselves. It can be extended to analyze
optimal formations, pull strategies, rotation frequency, and transient events
such as breakaways, chases, and regrouping behavior.

Future work can also broaden the race objective itself. Instead of assuming a
single goal such as minimizing time over a fixed distance, later formulations
could consider cases in which all four riders must finish, only one rider must
finish, or some subset must be preserved for later efforts. More complex
objectives could also include prioritizing stage-race success, maximizing point
accumulation, or balancing multiple sub-goals within one event. This would
make the framework more relevant to real competition, where riders and teams
rarely optimize for only one isolated outcome.

A further extension concerns the geometric representation of rider interaction.
Wheel-to-wheel distance, lateral offset, track curvature, and rider heading
could all be treated more continuously, rather than through only discrete
position-based assumptions. In such a formulation, riders who fall out of
energetically favorable positions could receive a performance penalty, while
unsafe spacing or near-collision states could also be penalized. This would
allow the framework to account not only for energy efficiency, but also for
stability, safety, and tactical structure.

\subsection{Robotics and Learning Perspective}

The framework extends naturally into a robotics and learning-based
setting in which riders, or more generally agents, are treated as
energy-constrained decision makers. In this view, agents could be assigned different power capacities, recovery characteristics, and drafting efficiencies, allowing the system to optimize workload allocation as well as overall energy use. This is especially relevant because real cycling teams are
heterogeneous: stronger and weaker riders do not contribute equally, and their
roles may change depending on the objective.

From a robotics perspective, the model could serve as the basis for learning 
policies that determine rotation timing, drafting proximity, and rider ordering, 
with penalties for non-optimal positioning or collision risk making it naturally 
compatible with multi-agent formation control. Time-varying conditions such as 
rotation frequency, recovery intervals, and elevation change could be incorporated 
explicitly, embedding the framework into a training environment where agents adapt 
spacing and role-switching in response to wind, grade, and remaining energy budget. 
In that sense, the cycling model may also serve as a structured benchmark for 
cooperative, energy-aware behavior in drag-dominated multi-agent systems.

\section{Conclusion}

This work developed a framework for analyzing solo and team cycling through
the combined lenses of mechanics, energy expenditure, and physiological
constraints. The results show that drafting and coordinated role rotation
provide clear energetic advantages, that these advantages can be captured
within a forward-and-inverse modeling structure, and that the resulting power
magnitudes remain consistent with published race and laboratory benchmarks.
By linking physical power demand to budget-limited task outcomes under
prescribed assumptions, the framework moves beyond descriptive cycling
analysis and toward a modeling perspective that is useful for both sport
and engineered multi-agent systems. The significance of this work is not only
that it explains the energetic value of cooperative riding in cycling, but also
that it provides a foundation for studying how coordinated behavior can be
designed, learned, and optimized in broader energy-constrained collective
systems.

\bibliographystyle{IEEEtran}
\bibliography{refs}
\end{document}